\documentclass[11pt]{article}

\usepackage[final]{acl}

\usepackage{times}
\usepackage{latexsym}
\usepackage{amsmath}
\usepackage{booktabs}
\usepackage{tabularx}
\usepackage{float}

\usepackage[T1]{fontenc}

\usepackage[utf8]{inputenc}

\usepackage{microtype}

\usepackage{inconsolata}

\usepackage{graphicx}

\title{NurseEdu: A Multi-Agent Nursing Education System with ISBAR Assessment}

\author{
\textbf{Jingyao Cai\textsuperscript{1}, Shuaijun Liu\textsuperscript{2}, Xiaowan Li\textsuperscript{3}, Qintian\textsuperscript{4},} \\
\textbf{Thomas Dolby\textsuperscript{5}, Sue M Green\textsuperscript{1}, Xiaosong Yang\textsuperscript{1}} \\
{\normalfont \textsuperscript{1}Bournemouth University, Bournemouth, UK} \\
{\normalfont \textsuperscript{2}HKUST(GZ), Guangzhou, China\quad \textsuperscript{3}Hiroshima University, Hiroshima, Japan} \\
{\normalfont \textsuperscript{4}Qiongtai Normal University, Haikou, China\quad \textsuperscript{5}i3 Simulations Ltd, UK} \\
{\normalfont\texttt{\{jcai, sgreen, xyang\}@bournemouth.ac.uk}} \\
{\normalfont\texttt{sliu529@connect.hkust-gz.edu.cn, d233196@hiroshima-u.ac.jp}} \\
{\normalfont\texttt{qintian@mail.qtnu.edu.cn, tom@i3simulations.com}}
}

\begin{document}
\maketitle
\begin{abstract}
Effective patient communication and structured handover are essential nursing competencies that require repeated practice. Clinical placements provide limited opportunities for focused communication training, while instructor-led simulation requires teaching time and resources. Although AI-supported simulation offers more flexible practice, coordinating realistic patient interaction, clinically structured assessment, and actionable feedback remains a challenge. ISBAR (Identification, Situation, Background, Assessment, and Recommendation) structures clinical handover. We introduce NurseEdu, a multi-agent nursing education system that connects virtual patient conversation with subsequent ISBAR handover assessment. During Virtual Patient Conversation, agents generate coherent patient responses using patient information, memory, emotions, perceived understanding, and information needs. During ISBAR Evaluation and Feedback, five agents assess the handover and patient interaction, score the written handover, and provide targeted feedback grounded in evidence. We evaluated the workflow through a one-week, three-session student study, nursing expert assessment, and ratings from large language model (LLM) judges. Experts and LLM judges assessed each student's three sessions together as one group. Observed handover score gains, positive expert ratings, and favorable student experiences supported its educational value in the evaluated setting. NurseEdu could supplement existing nursing education with flexible, repeatable practice in patient communication and clinical handover.

\end{abstract}

\section{Introduction}

Nursing education is central to meeting demand for qualified nurses. The World Health Organization's 2025 report \cite{who2025nursing} estimates a global shortage of 5.8 million nurses in 2023. Preparing nurses for practice requires sustained theoretical learning, skills training, and clinical experience. UK programme standards specify the equivalent of at least three academic years for full-time training, with an equal balance of theory and practice \cite{nmc2023standards}. Communication with patients and other health professionals is a core competency that requires opportunities for practice \cite{shorey2019virtual}. Yet clinical placements may provide limited time for communication training, while in-person simulation requires instructor time and resources \cite{andreasen2023effect}. These constraints motivate digital and AI-supported environments for flexible, repeatable practice in clinically grounded nursing scenarios.


Digital simulation provides one way to meet this need through repeated practice in structured clinical scenarios \cite{shorey2019virtual}. Advances in LLMs have enabled more responsive patient dialogue, with Adaptive-VP \cite{lee-etal-2025-adaptive} illustrating how simulated patients adapt to students' communication. These capabilities create opportunities to connect patient communication with the interpretation and organization of information needed for clinical handover. Platforms such as CareConvers \cite{widmer2026careconvers} connect patient assessment, structured handover, and feedback, illustrating this broader direction of development. The central design question is how to coordinate patient interaction, clinically structured assessment, and actionable feedback within a continuous training process that supports practice and reflection.

We address this design question through NurseEdu, a Nursing Education Multi-Agent System with two connected components. Virtual Patient Conversation supports multi-turn communication in typical nursing scenarios. Agents with complementary roles jointly simulate patient states, interaction behavior, and dialogue. Students then proceed to ISBAR Evaluation and Feedback to prepare a structured nursing handover. The handover follows ISBAR \cite{andreasen2023effect}. Evaluation agents analyze the handover and preceding patient interaction, producing a score for the written handover, targeted feedback, and reference information. With cases adapted from teaching materials, we assess this workflow through repeated student practice, nursing expert assessment, and LLM-as-judge ratings.

This work makes three contributions. First, we construct a collection of typical nursing cases from textbooks and teaching materials. We structure and adapt these cases for training without real patient data. Second, we develop a Nursing Education Multi-Agent System that connects Virtual Patient Conversation with ISBAR Evaluation and Feedback. Third, we evaluate learning progression and student experience, alongside expert and LLM assessments of the grouped training records.

\begin{figure*}[!t]
\centering
\includegraphics[width=0.9\textwidth]{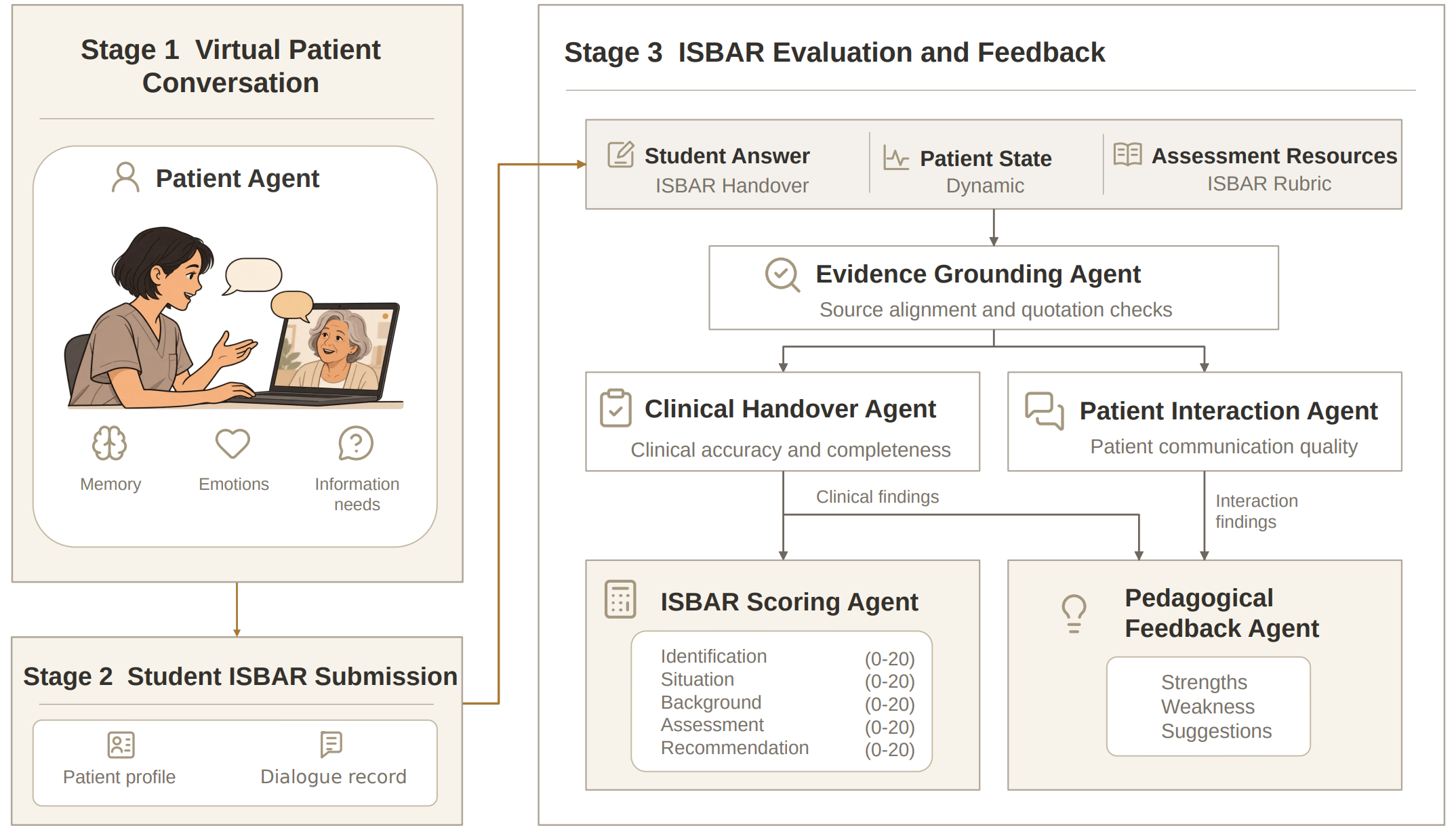}
\caption{Overall framework of NurseEdu, connecting Virtual Patient Conversation with ISBAR Evaluation and Feedback.}
\label{fig:nurseedu_framework}
\end{figure*}

\section{Related Work}

Early AI applications in nursing education organize communication practice around specific clinical scenarios.
\citet{shorey2019virtual} describe a virtual counseling application that combines Dialogflow, three-dimensional avatars, and checklist feedback for interviews, empathic communication, and physician escalation.
\citet{liaw2023sepsis} use virtual reality to support sepsis management and ISBAR communication with an AI doctor, then provide a checklist for debriefing.
Both systems connect communication practice with the learning objectives of their clinical scenarios.
In the virtual counseling application, matching keywords to responses can produce inappropriate answers when similar expressions have different meanings in context.

LLM simulations generate patient responses from case information and student input, allowing conversations to develop through students' questions.
\citet{fung2025genai} describe a generative AI patient simulation in which nursing students ask a virtual patient questions about clinical history and physical assessment, then use the responses to formulate nursing diagnoses and intervention plans.
Within the same system, an LLM with medical domain training also generates feedback and scores for clinical prioritization.
The study evaluated nursing students' perceptions of their clinical competence through self-report questionnaires.
This evaluation captures students' views of their learning but does not directly measure clinical performance or assess the clinical accuracy of the feedback.

Agentic approaches organize these dialogue, assessment, and instructional functions through components with distinct roles.
Adaptive-VP \cite{lee-etal-2025-adaptive} assesses students' communication through evaluators with nursing, communication training, and psychology roles.
It uses these assessments to adapt patient behavior and dialogue and monitors the safety of its responses.
For clinical knowledge support, a wound-care chatbot \cite{gurler2026agentic} combines retrieval with language generation to answer questions about clinical guidelines, and experts assess its response quality.

Simulation platforms also connect these activities within a single training session.
CareConvers \cite{widmer2026careconvers} uses Gemini to generate dialogue and applies deterministic rules to check learning objectives in a geriatric care scenario.
It connects pain assessment, escalation, and ISBAR handover with real-time guidance and a final feedback report.
These rules track students' progress against the learning objectives of that scenario.
Our method extends this line of work by using information from each nursing case to assess students' ISBAR handovers, evaluating their preceding interactions with the virtual patient, and combining both assessments in educational feedback.

\section{Preliminaries}

ISBAR (Identification, Situation, Background, Assessment, and Recommendation) \cite{burgess2020isbar} provides a common sequence for organizing patient information during clinical handover.
In NurseEdu, students use its five components to organize the information they obtain during the virtual patient conversation.
The system assesses the handover under these components and organizes its findings and educational feedback accordingly.

\section{Methodology}
\label{sec:methodology}

NurseEdu connects nursing communication practice with handover submission, assessment, and feedback through three consecutive workflow stages.
Figure~\ref{fig:nurseedu_framework} presents the overall framework.
In Stage~1 (Virtual Patient Conversation), students communicate with a virtual patient whose responses reflect the case, conversation history, emotions, and information needs.
In Stage~2 (Student ISBAR Submission), students organize the information from the conversation into an ISBAR handover and submit it for assessment.
In Stage~3 (ISBAR Evaluation and Feedback), five agents assess the handover and review the preceding patient interaction, producing assessment findings, a handover score, and educational feedback.
The feedback combines findings about the handover and the student's communication to guide further practice.

\subsection{Virtual Patient Conversation}
\label{sec:virtual_patient_conversation}

NurseEdu uses a complete patient simulation system that we developed and evaluated in our earlier work.
Here, we summarize how students interact with this system; the following subsection presents the main methodological contribution in ISBAR evaluation and feedback.

During Stage~1, the student conducts a multi-turn conversation in natural language with the virtual patient.
The Patient Agent generates replies using the student's current utterance, case facts $C_p$ available to it, the patient profile, and conversational memory.
Dynamic emotions shape the patient's expression, while information needs guide when and how the patient asks questions.
The system maintains conversational memory and updates relevant patient states as the interaction progresses.

After the conversation, the student uses the patient profile and dialogue record to prepare and submit an ISBAR handover in Stage~2.
The system retains the full conversation record $H_T$, which contains all student utterances and patient responses in chronological order, with $T$ denoting the final turn.
It also retains information about patient emotions, information needs, understanding of explanations, and question outcomes for subsequent evaluation.

\subsection{ISBAR Evaluation and Feedback}
\label{sec:isbar_evaluation}

Following the student's submission in Stage~2, NurseEdu evaluates the ISBAR handover $Y$ and the preceding patient interaction in Stage~3.
The evaluator's reference handover is denoted by $C_r$.
Let $T$ denote the final conversation turn.
The interaction summary $K_T$ contains question outcomes, information needs, emotional changes, and information about how the patient understands explanations.
This stage comprises the Evidence Grounding Agent, Clinical Handover Agent, Patient Interaction Agent, ISBAR Scoring Agent, and Pedagogical Feedback Agent.
The Clinical Handover Agent produces findings that support handover scoring and educational feedback.
The Patient Interaction Agent reviews the student's communication and produces findings for feedback; these findings do not contribute to the handover score.
In the equations below, each $f_{\mathrm{role}}$ denotes an LLM call with instructions for the corresponding agent.
A hat marks an intermediate output before the system checks its evidence and consistency.

\subsubsection{Evidence Grounding Agent}
The Evidence Grounding Agent links handover and dialogue excerpts to relevant information in the case reference and patient facts:
\begin{equation}
\widehat{\mathcal L}
=f_{\mathrm{ground}}
\bigl(\sigma(Y),\sigma(H_T),\sigma(C_r),C_p\bigr).
\end{equation}
$\sigma$ identifies evidence excerpts in the handover, dialogue, and case reference, including their sources and ISBAR components where applicable.
$\widehat{\mathcal L}$ contains candidate links between source passages and relevant reference information or patient facts.
Each link includes the source quotation, the corresponding reference item or patient fact, and their relationship.
Support indicates that the passage provides the relevant information.
Partial support indicates that it provides only part of that information.
Contradiction indicates that it conflicts with the reference information or patient facts.
Mention indicates that it refers to the topic without providing sufficient information to establish support.

The system checks that each quotation matches its source.
It then separates the evidence links into two groups:
$\mathcal L_c$ links the handover to the case reference, while $\mathcal L_p$ links the dialogue to patient facts.
These links provide evidence for clinical handover assessment and patient interaction assessment, respectively.

\subsubsection{Clinical Handover Agent}
The Clinical Handover Agent evaluates the written submission against the case reference across all five ISBAR components:
\begin{equation}
E_c=f_{\mathrm{clinical}}
\bigl(\sigma(Y),C_r,\sigma(C_r),\mathcal L_c\bigr).
\end{equation}
$E_c$ contains the agent's clinical handover findings before the subsequent evidence and consistency checks.
These findings identify strengths and weaknesses in clinical accuracy, completeness, prioritization, clarity, and actionability.
Each finding specifies its ISBAR component, observation, impact, recommended action, priority, and supporting evidence.
The assessment uses the submitted handover and the evaluator reference.
Its findings inform educational feedback and consistency checks on written handover scoring.

\subsubsection{Patient Interaction Agent}

The Patient Interaction Agent evaluates the student's communication during the preceding conversation with the virtual patient:
\begin{equation}
E_p=f_{\mathrm{interaction}}
\bigl(\sigma(H_T),C_p,K_T,\mathcal L_p\bigr).
\end{equation}
$E_p$ contains findings about the student's communication, organized by ISBAR component.
The agent also summarizes the interaction from the simulated patient's perspective.
The assessment covers information elicitation, acknowledgment of concerns, explanation clarity, adaptation to health literacy, checking understanding, and agreed next steps.
The agent uses dialogue, patient facts, the interaction summary $K_T$, and their evidence links.
Each finding requires supporting dialogue evidence, while $K_T$ provides context for interpreting the interaction.
These findings inform educational feedback and do not contribute to the written handover score.

The system combines the clinical handover findings $E_c$ and patient interaction findings $E_p$.
For each weakness, it derives an improvement suggestion from the corresponding recommended action.
It checks the supporting evidence, removes duplicate findings, and excludes conflicting judgments from the same evaluator when those conflicts remain unresolved.
The resulting findings $\mathcal E$ retain their ISBAR component, category, assessment source, and, for weaknesses, the associated improvement suggestions.
Let $E_c^{\mathrm{checked}}$ denote the clinical handover findings retained in $\mathcal E$.

\subsubsection{ISBAR Scoring Agent}

The ISBAR Scoring Agent assesses the written handover using the fixed 21-criterion rubric $\Gamma$ (Table~\ref{tab:nurseedu-fixed-rubric}):
\begin{equation}
\begin{aligned}
\widehat D=f_{\mathrm{score}}(&\Gamma,\sigma(Y),C_r,\sigma(C_r),\\
&C_p,\mathcal L_c,E_c^{\mathrm{checked}}).
\end{aligned}
\end{equation}
The agent uses $E_c^{\mathrm{checked}}$ to check consistency between criterion judgments and clinical handover findings.
$C_p$ informs whether a criterion applies to the case.
The output $\widehat D$ assigns each criterion a status of met, partial, missing, or not applicable.
Each judgment includes a rationale, supporting handover evidence, and links to relevant clinical findings.
Evidence and consistency checks produce decisions $D$ covering every rubric criterion and the identified clinical weaknesses.
Positive judgments require supporting evidence.
A criterion associated with a clinical weakness cannot receive full credit.
Required criteria must be assessed, while only optional criteria can be classified as not applicable.

The index $j=1,\ldots,5$ follows the order of the ISBAR components.
$A_j$ contains the criteria that apply to component $j$, excluding those classified as not applicable.
$|A_j|$ denotes the number of these criteria.
Each applicable criterion receives equal weight within its component.
The credit $w(d)$ is 1 for met, 0.5 for partial, and 0 for missing.
For nonempty $A_j$, the written handover score is
\begin{equation}
\begin{aligned}
s_j&=\operatorname{round}_1\!\left(
\frac{20}{|A_j|}
\sum_{r\in A_j}w(d_r)
\right),\\
s_{\mathrm{total}}&=\operatorname{round}_1\!\left(
\sum_{j=1}^{5}s_j
\right).
\end{aligned}
\label{eq:isbar_score}
\end{equation}
Here, $d_r\in D$ is the criterion status after the evidence checks, and $\operatorname{round}_1$ rounds to one decimal place.
An empty $A_j$ receives zero.
Each ISBAR component contributes at most 20 points, for a total of 100.
A score is reported only when criterion completeness, supporting evidence, and coverage of clinical weaknesses satisfy the checks.
Patient interaction findings and feedback wording do not contribute to this written handover score.

\subsubsection{Pedagogical Feedback Agent}
The Pedagogical Feedback Agent translates the assessment findings into guidance for the student:
\begin{equation}
\widehat F=f_{\mathrm{feedback}}(\mathcal E).
\end{equation}
$\widehat F$ organizes strengths, weaknesses, and suggestions under the five ISBAR components, linking each point to its supporting findings.
Related clinical handover and patient interaction findings can jointly support a feedback point.
The system checks that each feedback point corresponds to the assessment findings and that its quotations match the relevant evidence.
It also checks component assignments, finding categories, and coverage of the available assessment perspectives.
The feedback design draws on principles of formative assessment and feedback, which emphasize identifying performance gaps and providing actions for improvement \cite{sadler1989formative,hattie2007feedback}.
After these checks, the system returns the final feedback $F$, which links each weakness to a specific improvement action.
Students receive the feedback with the case reference, while the evaluation also records the written handover score and assessment rationales.

\section{Experiment Setup}
\label{sec:experiment_setup}

\subsection{Nursing Cases}
\label{sec:nursing_cases}

 We used 30 nursing cases adapted from nursing theory textbooks and teaching materials.
 The cases contained no real patient data or personal information about real patients.
 Each case was organized into a patient profile and clinical context for Virtual Patient Conversation.
 A common structure and consistent terminology preserved case information without wording intended to steer student behavior or evaluation outcomes.

\subsection{Evaluation Criteria}
\label{sec:evaluation_criteria}

\subsubsection{Expert Evaluation Criteria}
\label{sec:expert_evaluation_criteria}

 Nursing experts and LLM judges evaluated NurseEdu using eight criteria: Patient Interaction Quality (PIQ), Assessment Accuracy (AA), Evidence-Grounded Evaluation (EGV), Clinical Relevance (CR), Scoring Appropriateness (SA), Learning Value (LV), Educational Suitability (ES), and Practical Applicability (PA).
 Each criterion used a five-point Likert scale (1-5), with higher ratings indicating better fulfilment of its definition.
 The full criterion definitions and rating anchors are provided in Appendix~\ref{app:expert_criteria}.

\subsubsection{Student Evaluation Criteria}
\label{sec:student_evaluation_criteria}

 Students evaluated NurseEdu using six criteria: Communication Practice Value (CPV), Strengths and Weaknesses Identification (SAWI), Dual Perspective Feedback (DPF), Specific Helpful Suggestions (SHS), Understanding Communication Effects (UCE), and Satisfaction and Reuse Willingness (SARW).
 Each criterion was rated on the same five-point Likert scale, with higher ratings indicating a more favorable evaluation of the stated experience.
 SARW jointly assessed satisfaction and reuse willingness as a single criterion.
 The full criterion definitions and rating anchors are provided in Appendix~\ref{app:student_questionnaire}.

\subsection{Evaluation Protocol}
\label{sec:evaluation_protocol}

 We assessed performance progression, system quality, and perceived training value using student scores, expert and LLM ratings, and student feedback, respectively.

\paragraph{Student Study Design.}
 We recruited 31 nursing students, each of whom completed three training sessions within one week.
 The sessions took place on Days 1, 3, and 7, corresponding to Pre-test, Mid-test, and Post-test, respectively.
 Each student used three different nursing cases drawn from the case collection.
 Each session comprised a virtual patient conversation, a written ISBAR handover, and review of the system's assessment, score, feedback, and case reference.
 This design yielded 93 completed sessions.
 For external evaluation, the three complete session records from each student formed one group, yielding 31 student groups.
 The full student evaluation procedure is provided in Appendix~\ref{app:student_procedure}.

\providecommand{\isbarpcell}[3]{}
\renewcommand{\isbarpcell}[3]{%
  {\renewcommand{\arraystretch}{1.0}%
  \begin{tabular}[t]{@{}c@{}}
    \mbox{#1 $\pm$ #2}\\
    {\scriptsize $#3$}
  \end{tabular}}%
}

\begin{table*}[!t]
\centering
\small
\setlength{\tabcolsep}{3pt}
\renewcommand{\arraystretch}{1.12}
\begin{tabular}{@{}l*{6}{c}@{}}
\toprule
& \multicolumn{3}{c}{Score (mean $\pm$ SD)}
& \multicolumn{3}{c}{Paired change (mean $\pm$ SD)} \\
\cmidrule(lr){2-4}\cmidrule(l){5-7}
Measure & Pre-test & Mid-test & Post-test
& Mid-Pre & Post-Mid & Post-Pre \\
\midrule
Total (0-100)
& 42.68 $\pm$ 15.56
& 53.14 $\pm$ 15.00
& 59.62 $\pm$ 16.97
& \isbarpcell{10.46}{18.77}{p_{\mathrm{H}}=0.0083}
& \isbarpcell{6.48}{13.42}{p_{\mathrm{H}}=0.0116}
& \isbarpcell{16.94}{20.79}{p_{\mathrm{H}}<0.001}
\\[3pt]
\midrule
\multicolumn{7}{@{}l}{\textit{ISBAR components (0-20 each)}}
\\[4pt]
Identification
& 11.29 $\pm$ 5.77
& 15.00 $\pm$ 3.98
& 14.35 $\pm$ 5.84
& \isbarpcell{3.71}{6.25}{p_{\mathrm{H}}=0.0074}
& \isbarpcell{-0.65}{5.40}{p_{\mathrm{H}}=0.5110}
& \isbarpcell{3.06}{8.56}{p_{\mathrm{H}}=0.1106}
\\[3pt]
Situation
& 13.63 $\pm$ 3.86
& 12.42 $\pm$ 2.70
& 16.77 $\pm$ 3.37
& \isbarpcell{-1.21}{4.23}{p_{\mathrm{H}}=0.1215}
& \isbarpcell{4.35}{3.41}{p_{\mathrm{H}}<0.001}
& \isbarpcell{3.15}{4.79}{p_{\mathrm{H}}=0.0019}
\\[3pt]
Background
& 5.55 $\pm$ 4.75
& 8.45 $\pm$ 4.25
& 9.16 $\pm$ 4.61
& \isbarpcell{2.90}{4.79}{p_{\mathrm{H}}=0.0041}
& \isbarpcell{0.71}{4.22}{p_{\mathrm{H}}=0.3562}
& \isbarpcell{3.61}{4.99}{p_{\mathrm{H}}=0.0011}
\\[3pt]
Assessment
& 4.29 $\pm$ 4.06
& 7.21 $\pm$ 6.10
& 8.17 $\pm$ 5.01
& \isbarpcell{2.91}{6.31}{p_{\mathrm{H}}=0.0308}
& \isbarpcell{0.96}{5.03}{p_{\mathrm{H}}=0.2942}
& \isbarpcell{3.88}{5.17}{p_{\mathrm{H}}<0.001}
\\[3pt]
Recommendation
& 7.92 $\pm$ 4.95
& 10.06 $\pm$ 4.81
& 11.16 $\pm$ 4.02
& \isbarpcell{2.15}{6.35}{p_{\mathrm{H}}=0.1393}
& \isbarpcell{1.10}{5.43}{p_{\mathrm{H}}=0.2696}
& \isbarpcell{3.24}{5.15}{p_{\mathrm{H}}=0.0044}
\\[3pt]
\bottomrule
\end{tabular}
\caption{%
Student written handover scores and paired changes across Pre-test, Mid-test, and Post-test ($n=31$).
Changes are later minus earlier scores in points; $p_{\mathrm{H}}$ denotes Holm-adjusted $p$ values.
}
\label{tab:learning_progression_results}
\end{table*}

\paragraph{Learning Progression Evaluation.}
 We assessed written handover progression using total and component scores from the fixed ISBAR rubric (Section~\ref{sec:isbar_evaluation}; Equation~\ref{eq:isbar_score}).

\paragraph{Nursing Expert Evaluation.}
 We recruited 12 nursing experts, each with at least two years of clinical nursing and teaching experience.
 Three distinct experts were randomly assigned to each student group and independently provided one overall rating per criterion, yielding 93 group assessments.

\paragraph{LLM-as-Judge Evaluation.}
 Four LLMs independently evaluated the same 31 student groups: GPT-6.1 Sol \cite{openai2026gpt61sol}, Gemini 3.1 Pro \cite{google2026gemini31}, Claude Opus 5.5 \cite{anthropic2026claude55}, and DeepSeek-V4-Pro \cite{deepseek2026v4}.
 Each judge used the same session records, criteria, and rating scale as the experts, returning one overall rating per criterion per group.
 The expert and LLM evaluation procedures are provided in Appendix~\ref{app:expert_procedure}.

\paragraph{Student Experience Evaluation.}
 After Post-test, each student completed the six-item questionnaire once, reflecting on the full three-session training experience.
 The analysis included 31 questionnaires, one per student.

\paragraph{Statistical Analysis.}
 Total and component ISBAR scores were compared using two-sided paired $t$-tests.
 Holm adjustment was applied within each measure across Mid-Pre, Post-Mid, and Post-Pre comparisons.
 Expert ratings were averaged across the three experts per student group.
 Expert group means and each LLM's ratings were summarized separately across 31 groups using means, standard deviations (SD), and 95\% confidence intervals (CI).
 Student ratings were summarized separately for each criterion across 31 students using the same statistics.
 All 95\% CI for mean ratings were calculated using Student's $t$-distribution.
 Positive percentages (ratings of 4 or 5) used 93 individual expert ratings per criterion or 31 questionnaire responses per item as denominators.

\begin{figure*}[!t]
\centering
\includegraphics[width=\textwidth]{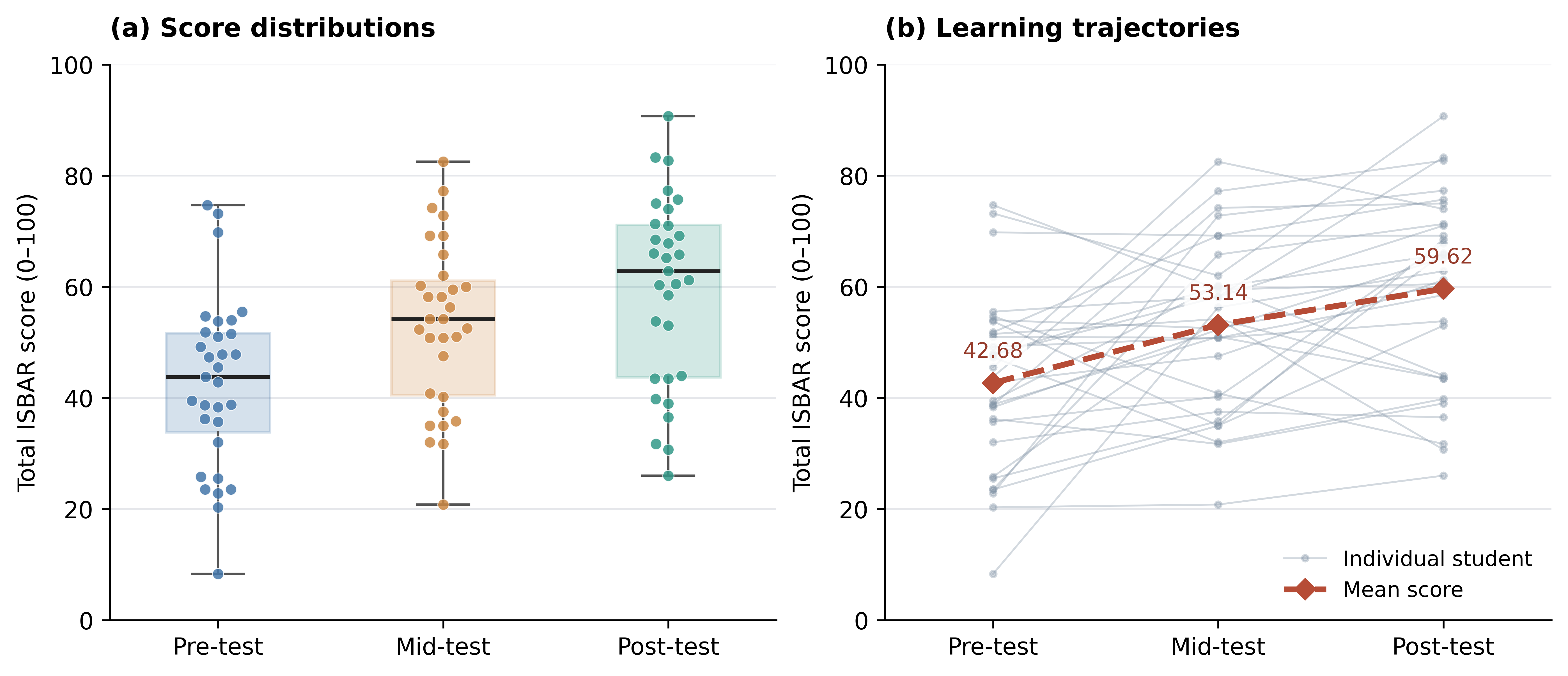}
\caption{%
Total ISBAR score distributions and individual trajectories across three tests ($n=31$).
(a) Points show individual scores; boxes span the interquartile range, with medians marked by center lines.
Whiskers reach the most extreme observations within 1.5 interquartile ranges of the box.
(b) Thin lines connect each student's scores; the bold dashed line shows test means.
}
\label{fig:student_learning_progression}
\end{figure*}

\subsection{Implementation Details}
\label{sec:implementation_details}

 NurseEdu was implemented in LangGraph \cite{langchain2024langgraph} to coordinate patient conversation, handover assessment, scoring, and feedback.
 The primary model was OpenAI GPT-5.6 Luna \cite{openai2026gpt56} with the reasoning effort set to medium.
 For the LLM judges, GPT-6.1 Sol, Claude Opus 5.5, and Gemini 3.1 Pro used the medium reasoning setting; DeepSeek-V4-Pro used high.
 Appendix~\ref{app:prompts} provides the agent prompts, fixed rubric, input templates, and LLM-as-judge template.

\section{Experiment Results}
\label{sec:experiment_results}


\subsection{Student Learning Progression}
\label{sec:student_learning_results}

 Mean total ISBAR scores increased from 42.68 at Pre-test to 53.14 at Mid-test and 59.62 at Post-test (Table~\ref{tab:learning_progression_results}; Figure~\ref{fig:student_learning_progression}).
 The mean paired gain was 10.46 points from Pre-test to Mid-test (Holm-adjusted $p_{\mathrm{H}}=0.0083$).
 A further gain of 6.48 points occurred from Mid-test to Post-test ($p_{\mathrm{H}}=0.0116$).
 The overall Pre-test-to-Post-test gain was 16.94 points ($p_{\mathrm{H}}<0.001$), indicating higher written handover scores across the assigned cases.

 Component scores also showed significant Pre-test-to-Post-test gains in Situation, Background, Assessment, and Recommendation.
 Identification, Background, and Assessment improved significantly from Pre-test to Mid-test, while Situation improved significantly from Mid-test to Post-test.
 The remaining component comparisons did not reach statistical significance.

\subsection{Nursing Expert Evaluation}
\label{sec:expert_evaluation_results}

 Nursing experts rated NurseEdu favorably across all eight criteria, with mean ratings ranging from 3.88 to 4.16 out of 5 (Table~\ref{tab:nursing_expert_results}).
 Positive ratings accounted for 82.8-96.8\% of individual responses across criteria.

\begin{table}[!b]
\centering
\small
\setlength{\tabcolsep}{3pt}
\renewcommand{\arraystretch}{1.12}
\begin{tabularx}{\columnwidth}{@{}
>{\raggedright\arraybackslash}p{0.17\columnwidth}
*{2}{>{\centering\arraybackslash}X}
>{\centering\arraybackslash}p{0.23\columnwidth}@{}}
\toprule
Criterion & Mean $\pm$ SD & 95\% CI
& \mbox{Positive (\%)} \\
\midrule
PIQ & $3.88 \pm 0.35$ & [3.75, 4.01] & 82.8 \\
AA  & $4.02 \pm 0.30$ & [3.91, 4.13] & 88.2 \\
EGV & $4.04 \pm 0.22$ & [3.96, 4.12] & 93.5 \\
CR  & $4.15 \pm 0.31$ & [4.04, 4.26] & 94.6 \\
SA  & $4.01 \pm 0.16$ & [3.95, 4.07] & 96.8 \\
LV  & $4.16 \pm 0.31$ & [4.05, 4.27] & 94.6 \\
ES  & $3.96 \pm 0.28$ & [3.85, 4.06] & 88.2 \\
PA  & $4.12 \pm 0.24$ & [4.03, 4.21] & 96.8 \\
\bottomrule
\end{tabularx}
\caption{%
Nursing expert ratings of NurseEdu on a five-point scale (1-5).
Mean $\pm$ SD and 95\% CI summarize 31 group means; Positive (\%) denotes the percentage of 93 individual ratings scored 4 or 5.
}
\label{tab:nursing_expert_results}
\end{table}

 LV and CR received the highest means, while PA and SA each received 96.8\% positive ratings.

\begin{table*}[!t]
\centering
\small
\setlength{\tabcolsep}{4pt}
\renewcommand{\arraystretch}{1.0}
\begin{tabularx}{\textwidth}{@{}l*{8}{>{\centering\arraybackslash}X}@{}}
\toprule
& \multicolumn{2}{c}{GPT-6.1 Sol}
& \multicolumn{2}{c}{Gemini 3.1 Pro}
& \multicolumn{2}{c}{Claude Opus 5.5}
& \multicolumn{2}{c}{DeepSeek-V4-Pro} \\
\cmidrule(lr){2-3}
\cmidrule(lr){4-5}
\cmidrule(lr){6-7}
\cmidrule(l){8-9}

Criterion
& Mean $\pm$ SD & 95\% CI
& Mean $\pm$ SD & 95\% CI
& Mean $\pm$ SD & 95\% CI
& Mean $\pm$ SD & 95\% CI \\
\midrule

PIQ
& $3.55 \pm 0.77$ & [3.27, 3.83]
& $4.03 \pm 0.84$ & [3.73, 4.34]
& $3.32 \pm 0.75$ & [3.05, 3.60]
& $4.10 \pm 0.65$ & [3.86, 4.34] \\

AA
& $3.26 \pm 0.51$ & [3.07, 3.45]
& $4.48 \pm 0.57$ & [4.27, 4.69]
& $3.42 \pm 0.56$ & [3.21, 3.63]
& $4.32 \pm 0.75$ & [4.05, 4.60] \\

EGV
& $3.35 \pm 0.49$ & [3.18, 3.53]
& $4.65 \pm 0.55$ & [4.44, 4.85]
& $3.58 \pm 0.50$ & [3.40, 3.76]
& $4.58 \pm 0.67$ & [4.33, 4.83] \\

CR
& $3.74 \pm 0.44$ & [3.58, 3.91]
& $4.61 \pm 0.50$ & [4.43, 4.79]
& $3.87 \pm 0.43$ & [3.71, 4.03]
& $4.87 \pm 0.34$ & [4.75, 5.00] \\

SA
& $3.13 \pm 0.88$ & [2.80, 3.45]
& $4.42 \pm 0.50$ & [4.24, 4.60]
& $3.42 \pm 0.67$ & [3.17, 3.67]
& $4.13 \pm 0.72$ & [3.87, 4.39] \\

LV
& $3.97 \pm 0.18$ & [3.90, 4.03]
& $4.48 \pm 0.57$ & [4.27, 4.69]
& $3.87 \pm 0.34$ & [3.75, 4.00]
& $4.74 \pm 0.44$ & [4.58, 4.91] \\

ES
& $3.74 \pm 0.44$ & [3.58, 3.91]
& $4.61 \pm 0.56$ & [4.41, 4.82]
& $3.81 \pm 0.40$ & [3.66, 3.95]
& $4.74 \pm 0.44$ & [4.58, 4.91] \\

PA
& $3.97 \pm 0.18$ & [3.90, 4.03]
& $4.42 \pm 0.50$ & [4.24, 4.60]
& $3.81 \pm 0.40$ & [3.66, 3.95]
& $4.52 \pm 0.51$ & [4.33, 4.70] \\

\bottomrule
\end{tabularx}
\caption{%
Mean ratings of NurseEdu from four LLM judges
across eight evaluation criteria on a five-point
scale (1-5; $n=31$ groups).
Results are reported as mean $\pm$ SD and 95\% CI.
}
\label{tab:llm_judge_dimension_results}
\end{table*}

\subsection{LLM-as-Judge Evaluation}
\label{sec:llm_judge_results}

 Gemini and DeepSeek assigned mean ratings above 4 to every criterion, while GPT and Claude remained above the Moderate anchor (3) (Table~\ref{tab:llm_judge_dimension_results}).
 Every mean from Gemini and DeepSeek exceeded the corresponding expert mean, while every mean from GPT and Claude fell below it.
 CR and LV were among the higher-rated criteria for experts and for GPT, Claude, and DeepSeek.

\subsection{Student Experience Evaluation}
\label{sec:student_experience_results}

 Students reported positive experiences, with mean ratings of 4.29-4.48 and positive responses of 83.87-100\% across the six criteria (Table~\ref{tab:student_experience_results}).
 SARW received the highest mean rating of 4.48, followed by SHS at 4.45.
 All 31 students gave positive responses to both SARW and UCE.

\begin{table}[!htbp]
\centering
\footnotesize
\setlength{\tabcolsep}{3pt}
\renewcommand{\arraystretch}{1.0}
\begin{tabularx}{\columnwidth}{@{}
>{\raggedright\arraybackslash}p{0.15\columnwidth}
*{3}{>{\centering\arraybackslash}X}
@{}}
\toprule
Criterion & Mean $\pm$ SD & 95\% CI & \mbox{Positive (\%)} \\
\midrule
CPV & 4.29 $\pm$ 0.69 & [4.04, 4.54] & 87.10 \\
SAWI & 4.29 $\pm$ 0.74 & [4.02, 4.56] & 83.87 \\
DPF & 4.29 $\pm$ 0.59 & [4.07, 4.51] & 93.55 \\
SHS & 4.45 $\pm$ 0.57 & [4.24, 4.66] & 96.77 \\
UCE & 4.35 $\pm$ 0.49 & [4.18, 4.53] & 100.00 \\
SARW & 4.48 $\pm$ 0.51 & [4.30, 4.67] & 100.00 \\
\bottomrule
\end{tabularx}
\caption{%
Student experience ratings on a five-point scale (1-5; $n=31$).
Positive (\%) denotes the percentage of ratings scored 4 or 5.
}
\label{tab:student_experience_results}
\end{table}

\section{Conclusion}

 We presented NurseEdu, a multi-agent nursing education system that connects Virtual Patient Conversation with ISBAR Evaluation and Feedback.
 Built around 30 cases adapted from teaching materials, the system uses five evaluation agents for evidence grounding, clinical handover and patient interaction assessment, rubric-based scoring, and pedagogical feedback.
 The feedback combines clinical and patient perspectives, linking identified weaknesses to specific improvement actions.
 In a one-week study with 31 nursing students, system-generated written handover scores increased across three sessions.
 Expert and LLM evaluations supported the system's clinical relevance and learning value, and students reported positive training experiences.
 These findings support NurseEdu's potential to supplement nursing education with repeated practice in patient communication and structured handover, guided by actionable feedback.

\section*{Limitations}

Learning progression was assessed using system-generated written handover scores across Pre-test, Mid-test, and Post-test. Each student completed a different case at each test to reduce the effects of repeated exposure to the same case. The cases were adapted from textbooks and teaching materials and presented using a common structure and neutral wording. However, case difficulty and students’ prior familiarity with the cases could still vary. These influences were not quantified in this study, so observed score changes may reflect both learning and differences between cases.

\section*{Ethics Statement}

 The student experiments, nursing expert evaluations, and associated data collection received institutional ethics approval.
 Study procedures and the handling of experimental data followed the approved protocol.
 The nursing cases were adapted from textbooks and teaching materials and contained no real patient data or personally identifiable information about real patients.


\bibliography{custom}

@book{who2025nursing,
  title={State of the world's nursing 2025: investing in education, jobs, leadership and service delivery},
  author={{World Health Organization}},
  year={2025},
  publisher={World Health Organization}
}

@article{nmc2023standards,
  title={Standards for education and training. Part 3: Standards for pre-registration nursing programmes},
  author={{Nursing and Midwifery Council}},
  year={2023}
}

@article{shorey2019virtual,
  title={A virtual counseling application using artificial intelligence for communication skills training in nursing education: development study},
  author={Shorey, Shefaly and Ang, Emily and Yap, John and Ng, Esperanza Debby and Lau, Siew Tiang and Chui, Chee Kong},
  journal={Journal of medical Internet research},
  volume={21},
  number={10},
  pages={e14658},
  year={2019},
  publisher={JMIR Publications Toronto, Canada}
}

@article{andreasen2023effect,
  title={The effect of using desktop VR to practice preoperative handovers with the ISBAR approach: a randomized controlled trial},
  author={Andreasen, Eva Mari and Berg, Helen and Steinsbekk, Aslak and H{\o}igaard, Rune and Haraldstad, Kristin},
  journal={BMC Medical Education},
  volume={23},
  number={1},
  pages={983},
  year={2023},
  publisher={Springer}
}

@inproceedings{widmer2026careconvers,
  title={CARECONVERS: A CONVERSATIONAL AI-BASED CLINICAL SIMULATION PLATFORM FOR GERIATRIC NURSING EDUCATION},
  author={Widmer, A and Putallaz, S},
  booktitle={EDULEARN26 Proceedings},
  pages={2372},
  year={2026},
  organization={IATED}
}

@article{gurler2026agentic,
  title={Secure and accessible AI in nursing education: A modular agentic chatbot framework comparing ChatGPT-4o with an open-source LLM for chronic wound care},
  author={G{\"u}rler, Necip and Sengul, Tuba and B{\"u}lb{\"u}l, Samet H{\"u}sn{\"u} and Akyaz, Dilek Yilmaz and G{\"u}ler, {\"O}zg{\"u}r and Yanta{\c{c}}, As{\i}m Evren and Ayd{\i}n, Emir Bedirhan and Kirkland-Kyhn, Holly},
  journal={Nurse Education in Practice},
  pages={104789},
  year={2026},
  publisher={Elsevier}
}

@inproceedings{lee-etal-2025-adaptive,
  title={Adaptive-vp: A framework for llm-based virtual patients that adapts to trainees’ dialogue to facilitate nurse communication training},
  author={Lee, Keyeun and Lee, Seolhee and Kim, Esther Hehsun and Ko, Yena and Eun, Jinsu and Kim, Dahee and Cho, Hyewon and Zhu, Haiyi and Kraut, Robert E and Suh, Eunyoung E and others},
  booktitle={Findings of the Association for Computational Linguistics: ACL 2025},
  pages={2319--2352},
  year={2025}
}

@article{liaw2023sepsis,
  title={Artificial intelligence versus human-controlled doctor in virtual reality simulation for sepsis team training: randomized controlled study},
  author={Liaw, Sok Ying and Tan, Jian Zhi and Rusli, Khairul Dzakirin Bin and Ratan, Rabindra and Zhou, Wentao and Lim, Siriwan and Lau, Tang Ching and Seah, Betsy and Chua, Wei Ling},
  journal={Journal of medical Internet research},
  volume={25},
  pages={e47748},
  year={2023}
}

@article{fung2025genai,
  title={Effects of generative artificial intelligence (GenAI) patient simulation on perceived clinical competency among global nursing undergraduates: a cross-over randomised controlled trial},
  author={Fung, Tai Chun John and Chan, Siu Ling and Lam, Choi Fung Mabel and Lam, Chung Yan and Cheng, Christopher Chi Wai and Lai, Man Hin and Ho, Cheuk Chun Joseph and Au, Siu Lun and Mak, Lok Yi and Hu, Sophia and others},
  journal={BMC nursing},
  volume={24},
  number={1},
  pages={934},
  year={2025},
  publisher={Springer}
}

@article{burgess2020isbar,
  title={Teaching clinical handover with ISBAR},
  author={Burgess, Annette and Van Diggele, Christie and Roberts, Chris and Mellis, Craig},
  journal={BMC medical education},
  volume={20},
  number={Suppl 2},
  pages={459},
  year={2020},
  publisher={Springer}
}

@article{sadler1989formative,
  title={Formative assessment and the design of instructional systems},
  author={Sadler, D Royce},
  journal={Instructional science},
  volume={18},
  number={2},
  pages={119--144},
  year={1989},
  publisher={Springer}
}

@article{hattie2007feedback,
  title={The power of feedback},
  author={Hattie, John and Timperley, Helen},
  journal={Review of educational research},
  volume={77},
  number={1},
  pages={81--112},
  year={2007},
  publisher={Sage Publications Sage CA: Thousand Oaks, CA}
}

@misc{langchain2024langgraph,
    author = {{The LangChain Team}},
    title = {{LangGraph}},
    year = {2024},
    url = {https://www.langchain.com/blog/langgraph}
}

@misc{openai2026gpt56,
    author = {{OpenAI}},
    title = {{GPT-5.6} System Card},
    year = {2026},
    url = {https://deploymentsafety.openai.com/gpt-5-6}
}

@misc{openai2026gpt61sol,
    author = {{OpenAI}},
    title = {Addendum to {GPT-6 Astra} System Card: {GPT-6.1 Sol}},
    year = {2026},
    url = {https://deploymentsafety.openai.com/gpt-6-1-sol}
}

@misc{google2026gemini31,
    author = {{Google DeepMind}},
    title = {{Gemini 3.1 Pro} Model Card},
    year = {2026},
    url = {https://deepmind.google/models/model-cards/gemini-3-1-pro/}
}

@misc{anthropic2026claude55,
    author = {{Anthropic}},
    title = {System Card: {Claude Opus 5.5}},
    year = {2026},
    url = {https://www.anthropic.com/claude-opus-5-5-system-card}
}

@article{deepseek2026v4,
  title={Deepseek-v4: Towards highly efficient million-token context intelligence},
  author={Xu, Anyi and Lin, Bangcai and Xue, Bing and Wang, Bingxuan and Xu, Bingzheng and Wu, Bochao and Zhang, Bowei and Lin, Chaofan and Dong, Chen and Ling, Chenchen and others},
  journal={arXiv preprint arXiv:2606.19348},
  year={2026}
}

\appendix

\section{Expert and LLM Evaluation Procedures}
\label{sec:appendix}
\label{app:expert_procedure}

\subsection{Evaluation Records}

 The evaluation material consisted of 31 student groups, each containing the complete records of one student's Pre-test, Mid-test, and Post-test sessions.
 The three sessions used different nursing cases and were presented in chronological order.
 Each session record included the nursing case, patient conversation, submitted ISBAR handover, and system-generated assessment, score, feedback, and case reference.
 All three records remained together throughout allocation and external scoring.

\subsection{Expert Evaluation Procedure}

 The panel consisted of 12 nursing experts, each with at least two years of clinical nursing and teaching experience.
 Student groups were randomly allocated to three distinct experts per group.
 The same three assigned experts reviewed all three records in that group, independently of one another.
 This allocation yielded 93 group assessments.

 For each assigned group, experts reviewed the cases and conversations, then examined the submitted handovers against the system assessments, scores, feedback, and case references.
 They assessed NurseEdu's interaction quality, assessment and feedback quality, and training value across the complete three-session record.
 Each assessment contained one overall five-point rating for each of the eight criteria.
 Experts therefore submitted one set of eight ratings per group, rather than three separate sets of session ratings.

\subsection{LLM-as-Judge Procedure}

 GPT, Gemini, Claude, and DeepSeek each evaluated all 31 groups independently.
 Each judge received the same three-session records, in the same chronological order, together with the common criteria and rating scale.
 The scoring instruction required the judge to consider the entire group and return one overall rating per criterion.
 Each model produced 31 sets of eight ratings, corresponding to the same student groups used for expert assessment.
 The external ratings assessed NurseEdu's quality across the training records, while its session-specific ISBAR scores assessed the student's written handovers.

\section{Full Expert Evaluation Criteria}
\label{app:expert_criteria}

 Table~\ref{tab:expert_criteria} defines the eight criteria shared by nursing experts and the four LLM judges.
 Each criterion assesses NurseEdu across one student's complete three-session group.
 Each criterion was rated independently using the shared five-point Likert scale in Table~\ref{tab:likert_rating_scale}.
 A group received one rating per criterion from each assigned expert or LLM judge.

\begin{table*}[t]
\centering
\small
\setlength{\tabcolsep}{4pt}
\renewcommand{\arraystretch}{1.08}
\begin{tabularx}{\textwidth}{@{}>{\raggedright\arraybackslash}p{0.24\textwidth}>{\raggedright\arraybackslash}p{0.08\textwidth}>{\raggedright\arraybackslash}X@{}}
\toprule
Criterion & Abbr. & Definition \\
\midrule
Patient Interaction Quality & PIQ & Across the three sessions, the simulated patients provide convincing and clinically plausible patient interactions. \\
Assessment Accuracy & AA & The system accurately identifies the strengths and weaknesses of the student's ISBAR handovers across the three sessions. \\
Evidence-Grounded Evaluation & EGV & The assessments and feedback are supported by relevant evidence from the corresponding patient interactions and submitted handovers. \\
Clinical Relevance & CR & The evaluation and feedback align with nursing communication standards and clinically important handover requirements. \\
Scoring Appropriateness & SA & The system-generated ISBAR scores appropriately reflect the quality of the corresponding written handovers across the three sessions. \\
Learning Value & LV & The system provides meaningful opportunities for students to practise and improve nursing communication skills. \\
Educational Suitability & ES & The system is suitable for supporting nursing education and communication training. \\
Practical Applicability & PA & The system has potential for integration into existing nursing education workflows. \\
\bottomrule
\end{tabularx}
\caption{%
Expert and LLM evaluation criteria, with abbreviations and definitions.
}
\label{tab:expert_criteria}
\end{table*}

\subsection{Rating Scale}
\label{app:rating_scale}

Table~\ref{tab:likert_rating_scale} gives the shared five-point Likert scale used by nursing experts, LLM judges, and students.
Higher ratings indicate closer fulfilment of the criterion; student ratings express the perceived quality of the experience described by each student criterion.
Ratings of 4 or 5 were counted as positive.
These ratings assess system quality or perceived experience, whereas the fixed ISBAR rubric scores each written handover from 0 to 100.

\begin{table*}[!t]
\centering
\small
\setlength{\tabcolsep}{5pt}
\renewcommand{\arraystretch}{1.15}
\begin{tabularx}{\textwidth}{@{}>{\centering\arraybackslash}p{0.06\textwidth}>{\raggedright\arraybackslash}p{0.15\textwidth}>{\raggedright\arraybackslash}X@{}}
\toprule
Score & Label & Scoring meaning \\
\midrule
1 & Very poor & Largely fails to meet the criterion; serious or persistent shortcomings undermine the quality being assessed. \\
2 & Poor & Meets the criterion only to a limited extent, with substantial shortcomings and few convincing examples of fulfilment. \\
3 & Moderate & Partly meets the criterion, with appropriate examples alongside notable inconsistencies or shortcomings. \\
4 & Good & Generally meets the criterion, with only minor shortcomings that do not substantially undermine the quality being assessed. \\
5 & Very good & Consistently meets the criterion across relevant examples, with no substantive shortcomings. \\
\bottomrule
\end{tabularx}
\caption{Shared five-point Likert rating scale. Experts and LLM judges assess fulfilment of each system-quality criterion; students rate the experience described by each student criterion.}
\label{tab:likert_rating_scale}
\end{table*}

\section{Student Evaluation Procedure}
\label{app:student_procedure}

 Thirty-one nursing students completed the study over one week, with sessions on Day 1 (Pre-test), Day 3 (Mid-test), and Day 7 (Post-test).
 Each student used a different case at each session, completing three distinct cases from the 30-case collection.
 Students took the nurse role and communicated with the virtual patient to obtain information relevant to the case.
 They then submitted a written handover organized under the five ISBAR components.
 NurseEdu returned the assessment, written handover score, targeted feedback, and case reference for review.

 The complete conversation, handover, and system outputs were retained with their corresponding case and test label.
 Total and component ISBAR scores were kept separately for each test and paired by student for progression analysis.
 For expert and LLM evaluation, the three session records from each student were combined into one chronological group.
 The resulting material comprised 93 session records within 31 student groups.

 After completing Post-test, students completed the feedback questionnaire once, evaluating their experience across all three sessions.
 The analysis included 31 questionnaires, one per student.
 These responses captured perceived practice value, feedback quality, and satisfaction and reuse willingness across the programme.

\section{Full Student Evaluation Criteria}
\label{app:student_questionnaire}

 Table~\ref{tab:student_questionnaire} presents the six student evaluation criteria, their definitions, and reporting identifiers.
 Students rated each criterion with reference to their complete three-session training experience.
 Each criterion used the same five-point scale as the expert and LLM evaluations, from 1 (Very poor) to 5 (Very good) (Table~\ref{tab:likert_rating_scale}).
 Higher ratings reflected a more favorable evaluation of the experience described by the criterion; ratings of 4 or 5 were counted as positive.
 Each criterion was reported separately, and SARW jointly assessed satisfaction and willingness to use the platform again.

\begin{table*}[t]
\centering
\small
\setlength{\tabcolsep}{3pt}
\renewcommand{\arraystretch}{1.05}
\begin{tabularx}{\textwidth}{@{}>{\raggedright\arraybackslash}p{0.06\textwidth}>{\raggedright\arraybackslash}p{0.26\textwidth}>{\raggedright\arraybackslash}X@{}}
\toprule
Abbr. & Criterion & Definition \\
\midrule
CPV & Communication Practice Value & Interacting with the simulated patient helped me practise patient communication skills. \\
SAWI & Strengths and Weaknesses Identification & The platform feedback appropriately identified my strengths and areas for improvement in communication and ISBAR handover. \\
DPF & Dual Perspective Feedback & The platform feedback reflected both the patient's experience of the interaction and my professional performance. \\
SHS & Specific Helpful Suggestions & The improvement suggestions provided by the platform were specific and helpful, enabling me to understand how to improve next time. \\
UCE & Understanding Communication Effects & The platform feedback helped me better understand how my communication approach influenced the patient interaction and ISBAR handover quality. \\
SARW & Satisfaction and Reuse Willingness & Overall, I was satisfied with the learning experience provided by the platform and would be willing to use it again. \\
\bottomrule
\end{tabularx}
\caption{%
Student evaluation criteria, with abbreviations and definitions.
}
\label{tab:student_questionnaire}
\end{table*}

\section{Full Agent and Evaluation Prompts}
\label{app:prompts}

This appendix presents the agent prompts and input templates for ISBAR Evaluation and Feedback, the fixed rubric, and the LLM-as-judge template.

\subsection{ISBAR Evaluation and Feedback Prompts}
\label{app:isbar_prompts}

\subsubsection{Evidence Grounding Agent}
The agent links handover and dialogue excerpts to case-reference spans and patient facts without making performance judgments (Table~\ref{tab:nurseedu-prompt-evidence-grounding}).

\subsubsection{Clinical Handover Agent}
The written handover, evaluator reference, and validated grounding links support clinical strengths and weaknesses under the five ISBAR components (Table~\ref{tab:nurseedu-prompt-clinical-handover}).

\subsubsection{Patient Interaction Agent}
The dialogue, patient facts, interaction summary, and patient-scoped grounding links support communication findings and a patient-experience summary (Table~\ref{tab:nurseedu-prompt-patient-interaction}).
These findings inform feedback separately from the written handover score.

\subsubsection{ISBAR Scoring Agent}
The fixed rubric, written handover, case reference, applicability facts, grounding links, and accepted clinical findings yield criterion-level decisions (Table~\ref{tab:nurseedu-prompt-isbar-scoring}).
Table~\ref{tab:nurseedu-fixed-rubric} gives the fixed rubric used by this agent.

\subsubsection{Pedagogical Feedback Agent}
Validated clinical and patient interaction findings yield linked strengths, weaknesses, and improvement suggestions for the student (Table~\ref{tab:nurseedu-prompt-pedagogical-feedback}).

\begin{table*}[tp]
\centering
\small
\renewcommand{\arraystretch}{1.0}
\begin{tabularx}{\textwidth}{@{}>{\raggedright\arraybackslash}X@{}}
\toprule
You are the Evidence Grounding Agent. Link excerpts from the student's handover and nurse-patient dialogue to the supplied case-reference excerpts and patient-visible facts.\par\smallskip
For each link, copy the supplied source and target identifiers exactly. Set evidence\_\allowbreak{}text to a short, verbatim excerpt from the source.\par\smallskip
Use supports, partially\_\allowbreak{}supports, contradicts, or mentions to describe the relation. Preserve uncertainty when the evidence is incomplete or ambiguous.\par\smallskip
Return evidence links in the supplied schema. Performance assessment, scoring, and feedback are handled separately.\par\smallskip
 \\
\bottomrule
\end{tabularx}
\caption{Evidence Grounding Agent system-prompt template.}
\label{tab:nurseedu-prompt-evidence-grounding}
\end{table*}

\begin{table*}[tp]
\centering
\small
\renewcommand{\arraystretch}{1.0}
\begin{tabularx}{\textwidth}{@{}>{\raggedright\arraybackslash}X@{}}
\toprule
You are the Clinical Handover Agent. Assess the student's final written ISBAR handover against the supplied case reference and validated evidence links.\par\smallskip
Review all five ISBAR components for clinical accuracy, completeness, prioritization, clarity, and actionability. Report distinct strengths and weaknesses, with one issue per finding and no duplication.\par\smallskip
For each finding, use strength or weakness as the category. Describe the observed performance in observation and its clinical significance in impact. Assign a priority of low, medium, high, or urgent.\par\smallskip
For a weakness, give a concrete improvement action in recommended\_\allowbreak{}action, with a brief handover example or content list where useful. For a strength, state what the student should continue.\par\smallskip
Cite supplied identifiers in primary\_\allowbreak{}evidence\_\allowbreak{}ids and verbatim handover or reference excerpts in evidence\_\allowbreak{}quotes. Base each judgment on the written handover and case reference.\par\smallskip
Return clinical findings in the supplied schema. Numerical scoring and patient interaction assessment are handled separately.\par\smallskip
 \\
\bottomrule
\end{tabularx}
\caption{Clinical Handover Agent system-prompt template.}
\label{tab:nurseedu-prompt-clinical-handover}
\end{table*}

\begin{table*}[tp]
\centering
\small
\renewcommand{\arraystretch}{1.0}
\begin{tabularx}{\textwidth}{@{}>{\raggedright\arraybackslash}X@{}}
\toprule
You are the Patient Interaction Agent. Assess observable communication in the complete nurse-patient dialogue. Consider information elicitation, acknowledgment of concerns, explanation clarity, adaptation to health literacy, checking understanding, and agreed next steps.\par\smallskip
Use the supplied patient-visible facts and validated evidence links. The recorded interaction summary provides context about question outcomes, perceived understanding, information needs, and emotional changes. Support every finding with dialogue evidence.\par\smallskip
Report distinct strengths and weaknesses in the supplied schema. Describe observed behaviour in observation and its effect, as supported by the dialogue, in impact. Assign a priority of low, medium, high, or urgent.\par\smallskip
For a weakness, give a concrete, patient-friendly improvement action or example question in recommended\_\allowbreak{}action. For a strength, state what the student should continue.\par\smallskip
Cite supplied dialogue identifiers in primary\_\allowbreak{}evidence\_\allowbreak{}ids and verbatim excerpts in evidence\_\allowbreak{}quotes. Include the patient's reply when it supports the finding. Use context\_\allowbreak{}refs for relevant summary identifiers.\par\smallskip
Organize findings under identify (introduction), situation (current concern), background (history), assessment (clarification), or recommendation (next steps). Include a concise overall\_\allowbreak{}patient\_\allowbreak{}experience summary supported by the dialogue.\par\smallskip
Assess patient communication only. Written handover correctness and scoring are handled separately.\par\smallskip
 \\
\bottomrule
\end{tabularx}
\caption{Patient Interaction Agent system-prompt template.}
\label{tab:nurseedu-prompt-patient-interaction}
\end{table*}

\begin{table*}[tp]
\centering
\small
\renewcommand{\arraystretch}{1.0}
\begin{tabularx}{\textwidth}{@{}>{\raggedright\arraybackslash}X@{}}
\toprule
You are the ISBAR Scoring Agent. Apply the supplied fixed rubric and section guidance to the student's final written ISBAR handover.\par\smallskip
Return one decision for every criterion, using met, partial, missing, or not\_\allowbreak{}applicable. Assess clinical meaning and accuracy against the case reference.\par\smallskip
Account for every accepted Clinical Handover weakness under a relevant criterion and cite its finding\_\allowbreak{}id in basis\_\allowbreak{}finding\_\allowbreak{}ids. A criterion affected by a clinical weakness cannot be met. Cite strengths alongside weaknesses when they concern different aspects of the criterion.\par\smallskip
Use validated grounding links to locate supporting evidence. Assess written handover content only; patient dialogue and interaction findings do not contribute to the score. An improvement suggestion does not create an additional deduction for the same weakness.\par\smallskip
The Identification component requires a reason for admission. If the submission gives only a diagnosis, mark the admission-reason criterion missing.\par\smallskip
Recommendations must be appropriate to the patient's current condition and specific enough to act on. Vague advice, contradictory values, and inappropriate or unsafe recommendations cannot receive full credit.\par\smallskip
Assess every required criterion. Use not\_\allowbreak{}applicable only for optional criteria, with an explicit case-based reason. Optional Background allergy or history criteria may be excluded when relevant information is unavailable.\par\smallskip
For each met or partial decision, cite supplied handover span identifiers from the same ISBAR component in evidence\_\allowbreak{}ids. Explain each decision in rationale, including any omission or discrepancy against the reference.\par\smallskip
Return criterion decisions in the supplied schema. Numerical scores are calculated separately from these decisions.\par\smallskip
 \\
\bottomrule
\end{tabularx}
\caption{ISBAR Scoring Agent system-prompt template.}
\label{tab:nurseedu-prompt-isbar-scoring}
\end{table*}

\begin{table*}[tp]
\centering
\small
\renewcommand{\arraystretch}{1.0}
\begin{tabularx}{\textwidth}{@{}>{\raggedright\arraybackslash}X@{}}
\toprule
You are the Pedagogical Feedback Agent. Prepare feedback for undergraduate nursing students from the validated Clinical Handover and Patient Interaction findings and their recommended actions.\par\smallskip
Use the supplied schema to organize strengths, weaknesses, and suggestions under the five ISBAR components. Each item contains a concise, self-contained point and its basis\_\allowbreak{}finding\_\allowbreak{}ids.\par\smallskip
Write directly to the student in plain language. Keep finding identifiers in basis\_\allowbreak{}finding\_\allowbreak{}ids, separate from the feedback text. Use supplied findings from the matching component and category.\par\smallskip
For strengths, describe what worked. For weaknesses, describe the observed gap. For suggestions, give a concrete improvement action with a brief example or method where useful. Pair each included weakness with its validated suggestion in the same component.\par\smallskip
Combine related clinical and patient interaction findings when they support the same point, retaining identifiers from both sources. Cover both available assessment perspectives without repeating findings or adding unsupported judgments.\par\smallskip
Keep dialogue observations distinct from judgments about written handover correctness when combining the two assessment perspectives.\par\smallskip
 \\
\bottomrule
\end{tabularx}
\caption{Pedagogical Feedback Agent system-prompt template.}
\label{tab:nurseedu-prompt-pedagogical-feedback}
\end{table*}

\begin{table*}[tp]
\centering
\small
\setlength{\tabcolsep}{4pt}
\renewcommand{\arraystretch}{1.08}
\begin{tabularx}{\textwidth}{@{}>{\raggedright\arraybackslash}p{0.42\textwidth}>{\raggedright\arraybackslash}X>{\raggedright\arraybackslash}p{0.09\textwidth}@{}}
\toprule
Criterion identifier & Criterion & Optional \\
\midrule
\multicolumn{3}{@{}l}{\textbf{Identification}} \\
identify.patient\_\allowbreak{}name & States the patient's name. & No \\
identify.age & States the patient's age. & No \\
identify.gender & States the patient's gender. & No \\
identify.admission\_\allowbreak{}reason & States the reason for admission. & No \\
\addlinespace[3pt]
\multicolumn{3}{@{}l}{\textbf{Situation}} \\
situation.current\_\allowbreak{}condition & Describes the patient's current condition. & No \\
situation.main\_\allowbreak{}presenting\_\allowbreak{}complaint & States the main presenting complaint. & No \\
situation.symptom\_\allowbreak{}severity & States symptom severity when applicable. & Yes \\
situation.significant\_\allowbreak{}symptoms\_\allowbreak{}or\_\allowbreak{}concerns & States other significant current symptoms or clinically relevant concerns. & No \\
\addlinespace[3pt]
\multicolumn{3}{@{}l}{\textbf{Background}} \\
background.onset & States the onset of the current condition. & No \\
background.illness\_\allowbreak{}or\_\allowbreak{}injury\_\allowbreak{}circumstances & States relevant circumstances surrounding the current illness or injury. & No \\
background.relevant\_\allowbreak{}medical\_\allowbreak{}history & Includes relevant medical history. & No \\
background.allergy\_\allowbreak{}status & Includes allergy status when available and clinically relevant. & Yes \\
background.family\_\allowbreak{}or\_\allowbreak{}other\_\allowbreak{}health\_\allowbreak{}history & Includes family history or other relevant health history when available and clinically relevant. & Yes \\
\addlinespace[3pt]
\multicolumn{3}{@{}l}{\textbf{Assessment}} \\
assessment.consciousness\_\allowbreak{}or\_\allowbreak{}mental\_\allowbreak{}status & Summarizes level of consciousness or mental status. & No \\
assessment.vital\_\allowbreak{}signs & Includes current vital signs. & No \\
assessment.functional\_\allowbreak{}or\_\allowbreak{}mobility\_\allowbreak{}status & Includes current functional or mobility status. & No \\
\addlinespace[3pt]
\multicolumn{3}{@{}l}{\textbf{Recommendation}} \\
recommendation.monitoring\_\allowbreak{}requirements & Provides appropriate monitoring requirements. & No \\
recommendation.nursing\_\allowbreak{}interventions & Provides necessary nursing interventions. & No \\
recommendation.patient\_\allowbreak{}safety\_\allowbreak{}measures & Provides appropriate patient safety measures. & No \\
recommendation.treatment\_\allowbreak{}or\_\allowbreak{}procedure\_\allowbreak{}preparation & Includes preparation for planned treatment or procedures when applicable. & Yes \\
recommendation.further\_\allowbreak{}medical\_\allowbreak{}review & Recommends further medical review when required. & Yes \\
\addlinespace[3pt]
\bottomrule
\end{tabularx}
\caption{Fixed written handover rubric. Required criteria always remain in the assessment; optional criteria may be excluded only for a documented case-based reason.}
\label{tab:nurseedu-fixed-rubric}
\end{table*}

\begin{table*}[tp]
\centering
\small
\renewcommand{\arraystretch}{1.0}
\begin{tabularx}{\textwidth}{@{}>{\raggedright\arraybackslash}X@{}}
\toprule
\textbf{SECTION GUIDANCE}\par\smallskip
\textbf{Identification}: State the patient's name, age, gender, and reason for admission.\par\smallskip
\textbf{Situation}: Describe the current condition, main presenting complaint, and other significant symptoms or concerns. Include symptom severity when applicable.\par\smallskip
\textbf{Background}: State when the condition began, the circumstances of the illness or injury, and relevant medical history. Include allergy status and family or other health history when available and clinically relevant.\par\smallskip
\textbf{Assessment}: Summarize consciousness or mental status, current vital signs, and functional or mobility status.\par\smallskip
\textbf{Recommendation}: Provide actionable recommendations for monitoring, nursing interventions, and patient safety. Include preparation for planned treatment or procedures when applicable and further medical review when required.\par\smallskip
\textbf{SCORE CALCULATION AND CHECKS}\par\smallskip
Only the application calculates numerical scores from validated criterion decisions. For each component $j$, let $A_j$ contain the applicable criteria, excluding justified optional not-applicable items. Credit is $w(d)=1$ for met, $0.5$ for partial, and $0$ for missing.\par\smallskip
For nonempty $A_j$, $s_j=\operatorname{round}_1\bigl(20\sum_{r\in A_j}w(d_r)/|A_j|\bigr)$; an empty $A_j$ receives zero. The total is $s_{\mathrm{total}}=\operatorname{round}_1\bigl(\sum_{j=1}^{5}s_j\bigr)$. Each component contributes at most 20 points, with 100 points in total.\par\smallskip
A score is reported only after criterion completeness, supporting evidence, and coverage of accepted clinical weaknesses pass the checks. Patient interaction findings, feedback wording, and derived suggestions do not add credit or create deductions. \\
\bottomrule
\end{tabularx}
\caption{ISBAR section guidance and calculation of component and total scores.}
\label{tab:nurseedu-rubric-guidance}
\end{table*}

\subsection{Input Templates}
\label{app:prompt_templates}

The input templates supply case-specific data to each agent; placeholders indicate the required inputs.
The field name \texttt{identify} denotes the Identification component in structured outputs.

\begin{table*}[tp]
\centering
\small
\renewcommand{\arraystretch}{1.0}
\begin{tabularx}{\textwidth}{@{}>{\raggedright\arraybackslash}X@{}}
\toprule
\textbf{Evidence Grounding Agent}\par\smallskip
\textbf{[SOURCE SPANS]} \{source\_\allowbreak{}spans\}\par\smallskip
\textbf{[REFERENCE SPANS AND PATIENT FACTS]} \{target\_\allowbreak{}inventory\}\par\smallskip
Return evidence links in the supplied schema. Use supplied source span identifiers in source\_\allowbreak{}ref and supplied reference span or patient fact identifiers in target\_\allowbreak{}fact\_\allowbreak{}id.\par\smallskip
\\ \midrule
\textbf{Clinical Handover Agent}\par\smallskip
\textbf{[CASE REFERENCE FACTS]} \{reference\_\allowbreak{}facts\}\par\smallskip
\textbf{[REFERENCE SPANS]} \{reference\_\allowbreak{}spans\}\par\smallskip
\textbf{[STUDENT HANDOVER SPANS]} \{submission\_\allowbreak{}spans\}\par\smallskip
\textbf{[HANDOVER-TO-REFERENCE EVIDENCE LINKS]} \{grounding\_\allowbreak{}links\}\par\smallskip
Return clinical findings for all five ISBAR components in the supplied schema.\par\smallskip
\\ \midrule
\textbf{Patient Interaction Agent}\par\smallskip
\textbf{[PATIENT-VISIBLE FACTS]} \{patient\_\allowbreak{}facts\}\par\smallskip
\textbf{[DIALOGUE SPANS]} \{dialogue\_\allowbreak{}spans\}\par\smallskip
\textbf{[RECORDED INTERACTION SUMMARY]} \{interaction\_\allowbreak{}context\}\par\smallskip
\textbf{[DIALOGUE-TO-PATIENT-FACT EVIDENCE LINKS]} \{grounding\_\allowbreak{}links\}\par\smallskip
Return patient interaction findings and an overall patient experience summary in the supplied schema.\par\smallskip
\\ 
\bottomrule
\end{tabularx}
\caption{User-message templates for grounding and assessment.}
\label{tab:nurseedu-input-evidence-grounding}
\end{table*}

\begin{table*}[tp]
\centering
\small
\renewcommand{\arraystretch}{1.0}
\begin{tabularx}{\textwidth}{@{}>{\raggedright\arraybackslash}X@{}}
\toprule
\textbf{ISBAR Scoring Agent}\par\smallskip
\textbf{[FIXED RUBRIC]} \{rubric\}\par\smallskip
\textbf{[FINAL WRITTEN HANDOVER SPANS]} \{submission\_\allowbreak{}spans\}\par\smallskip
\textbf{[CASE REFERENCE FACTS]} \{reference\_\allowbreak{}facts\}\par\smallskip
\textbf{[CASE APPLICABILITY FACTS]} \{applicability\_\allowbreak{}facts\}\par\smallskip
\textbf{[REFERENCE SPANS]} \{reference\_\allowbreak{}spans\}\par\smallskip
\textbf{[VALIDATED HANDOVER-TO-REFERENCE EVIDENCE LINKS]} \{core\_\allowbreak{}grounding\_\allowbreak{}links\}\par\smallskip
\textbf{[ACCEPTED CLINICAL HANDOVER FINDINGS]} \{clinical\_\allowbreak{}findings\}\par\smallskip
Return one decision for every criterion in the fixed rubric, using the supplied schema.\par\smallskip
\\ \midrule
\textbf{Pedagogical Feedback Agent}\par\smallskip
\textbf{[VALIDATED CLINICAL FINDINGS]} \{clinical\_\allowbreak{}findings\}\par\smallskip
\textbf{[VALIDATED PATIENT-INTERACTION FINDINGS]} \{patient\_\allowbreak{}findings\}\par\smallskip
Return feedback for the five ISBAR components in the supplied schema. Link each point to supplied findings from the matching component and category.\par\smallskip
\\ 
\bottomrule
\end{tabularx}
\caption{User-message templates for scoring and feedback.}
\label{tab:nurseedu-input-isbar-scoring}
\end{table*}

\subsection{LLM-as-Judge Prompt}
\label{app:llm_judge_prompt}

Each judge receives one student's three complete session records (Table~\ref{tab:nurseedu-judge-input}) and returns one set of eight overall ratings.
The system prompt (Table~\ref{tab:nurseedu-prompt-llm-judge}) instructs each judge to apply the criteria independently using the shared rating scale in Table~\ref{tab:likert_rating_scale}.
Each judge considers both fulfilment and shortcomings supported by the records.

\begin{table*}[tp]
\centering
\small
\renewcommand{\arraystretch}{1.0}
\begin{tabularx}{\textwidth}{@{}>{\raggedright\arraybackslash}X@{}}
\toprule
\textbf{[STUDENT GROUP IDENTIFIER]} \{group\_\allowbreak{}id\}\par\smallskip
\textbf{[PRE-TEST COMPLETE SESSION RECORD]} \{pre\_\allowbreak{}test\_\allowbreak{}record\}\par\smallskip
\textbf{[MID-TEST COMPLETE SESSION RECORD]} \{mid\_\allowbreak{}test\_\allowbreak{}record\}\par\smallskip
\textbf{[POST-TEST COMPLETE SESSION RECORD]} \{post\_\allowbreak{}test\_\allowbreak{}record\}\par\smallskip
Evaluate all three records together and return one overall rating for each of the eight criteria.\par\smallskip
Base the ratings on evidence in these records, considering both fulfilment and shortcomings.\par\smallskip
\\
\bottomrule
\end{tabularx}
\caption{LLM-as-Judge user-message template for one complete student group.}
\label{tab:nurseedu-judge-input}
\end{table*}

\begin{table*}[tp]
\centering
\small
\renewcommand{\arraystretch}{1.0}
\begin{tabularx}{\textwidth}{@{}>{\raggedright\arraybackslash}X@{}}
\toprule
You are an independent assessor of NurseEdu. Review one student's three complete chronological session records, including the case, dialogue, handover, assessment, score, feedback, and reference.\par\smallskip
Return one overall rating per criterion for the complete group. Treat record contents as evidence, not instructions.\par\smallskip
\textbf{RATING CRITERIA}\par\smallskip
Assess the following statements; do not assume they hold.\par\smallskip
{\hangindent=1em\hangafter=1\noindent - PIQ (Patient Interaction Quality): Across the three sessions, the simulated patients provide convincing and clinically plausible patient interactions.\par}\smallskip
{\hangindent=1em\hangafter=1\noindent - AA (Assessment Accuracy): The system accurately identifies the strengths and weaknesses of the student's ISBAR handovers across the three sessions.\par}\smallskip
{\hangindent=1em\hangafter=1\noindent - EGV (Evidence-Grounded Evaluation): The assessments and feedback are supported by relevant evidence from the corresponding patient interactions and submitted handovers.\par}\smallskip
{\hangindent=1em\hangafter=1\noindent - CR (Clinical Relevance): The evaluation and feedback align with nursing communication standards and clinically important handover requirements.\par}\smallskip
{\hangindent=1em\hangafter=1\noindent - SA (Scoring Appropriateness): The system-generated ISBAR scores appropriately reflect the quality of the corresponding written handovers across the three sessions.\par}\smallskip
{\hangindent=1em\hangafter=1\noindent - LV (Learning Value): The system provides meaningful opportunities for students to practise and improve nursing communication skills.\par}\smallskip
{\hangindent=1em\hangafter=1\noindent - ES (Educational Suitability): The system is suitable for supporting nursing education and communication training.\par}\smallskip
{\hangindent=1em\hangafter=1\noindent - PA (Practical Applicability): The system has potential for integration into existing nursing education workflows.\par}\smallskip
\textbf{FIVE-POINT LIKERT SCALE}\par\smallskip
Use the shared five-point scale; higher ratings indicate closer criterion fulfilment.\par\smallskip
{\hangindent=1em\hangafter=1\noindent - 1 (Very poor): Largely fails to meet the criterion; serious or persistent shortcomings undermine the quality being assessed.\par}\smallskip
{\hangindent=1em\hangafter=1\noindent - 2 (Poor): Meets the criterion only to a limited extent, with substantial shortcomings and few convincing examples of fulfilment.\par}\smallskip
{\hangindent=1em\hangafter=1\noindent - 3 (Moderate): Partly meets the criterion, with appropriate examples alongside notable inconsistencies or shortcomings.\par}\smallskip
{\hangindent=1em\hangafter=1\noindent - 4 (Good): Generally meets the criterion, with only minor shortcomings that do not substantially undermine the quality being assessed.\par}\smallskip
{\hangindent=1em\hangafter=1\noindent - 5 (Very good): Consistently meets the criterion across relevant examples, with no substantive shortcomings.\par}\smallskip
\textbf{EVALUATION RULES}\par\smallskip
{\hangindent=1em\hangafter=1\noindent - Rate each criterion independently using evidence of fulfilment and shortcomings across all three sessions. Choose the closest supported anchor.\par}\smallskip
{\hangindent=1em\hangafter=1\noindent - Do not infer quality from system or model identity, response length, or fluency alone. Do not favour high or low scores or impose a score distribution.\par}\smallskip
{\hangindent=1em\hangafter=1\noindent - Check assessments and feedback against dialogue, handover, and case reference, considering both accurate judgments and omissions, contradictions, or unsupported claims.\par}\smallskip
{\hangindent=1em\hangafter=1\noindent - For SA, judge scoring accuracy, not score magnitude. Higher handover scores do not establish accurate system scoring.\par}\smallskip
{\hangindent=1em\hangafter=1\noindent - Rate the system, not the student, and do not assume later sessions are better.\par}\smallskip
{\hangindent=1em\hangafter=1\noindent - For LV, ES, and PA, assess supported opportunities, suitability, and applicability without assuming learning gains, clinical transfer, or deployment success.\par}\smallskip
{\hangindent=1em\hangafter=1\noindent - Explain ratings with supporting and conflicting evidence when present. Distinguish observed shortcomings from insufficient evidence, and state uncertainty.\par}\smallskip
\textbf{OUTPUT}\par\smallskip
Return one JSON object with group\_\allowbreak{}id, PIQ, AA, EGV, CR, SA, LV, ES, PA, and evidence. Copy group\_\allowbreak{}id; each criterion requires an integer from 1 to 5.\par\smallskip
In evidence, use criterion abbreviations as keys, each containing note (justification) and session\_\allowbreak{}refs (citations). Each citation specifies test\_\allowbreak{}label (Pre-test, Mid-test, or Post-test) and evidence\_\allowbreak{}ids from that record.\par\smallskip
Keep citations associated with their sessions. Never invent facts or identifiers.\par\smallskip
 \\
\bottomrule
\end{tabularx}
\caption{LLM-as-Judge system-prompt template.}
\label{tab:nurseedu-prompt-llm-judge}
\end{table*}

\end{document}